# The influence of counterion and pH on the structure of adsorbed chitosan at high ionic strength

Steven Donaldson[1,⊥], Lionel Bureau[2,*], Fabien Leonforte[3], Andrew J. Greaves[3] and Gustavo S. Luengo[3,*]

[1]Département de Physique, Ecole Normale Supérieure, PSL Research University, CNRS
24 rue Lhomond, 75005 Paris, France
[2] Université Grenoble Alpes, CNRS, LIPhy, 38000 Grenoble, France
[3]L’OREAL Research and Innovation, Aulnay sous Bois, France

## Abstract

*Hypothesis*
The interfacial conformation of adsorbed chains of chitosan is mainly governed, at high ionic strength, by pH-dependent protonation of the polymer backbone rather than by the specific chemical nature of the associated counterion.

*Experiments and simulations*
We used a Surface Force Apparatus (SFA) to measure normal forces between negatively charged mica surfaces bearing adsorbed chitosan (acetate or lactate salt, 17% degree of acetylation) as a function of pH (3, 7, 10) at fixed ionic strength (100 mM NaCl). Complementary Single-Chain-in-Mean-Field (SCMF) simulations of chitosan chains were performed to obtain monomer density profiles and film thickness as a function of pH, degree of acetylation, and counterion type.

*Findings*
At neutral pH, acetate and lactate counterions yield indistinguishable steric repulsion force profiles, whose range is on the order of the Flory radius of the chitosan chains. These counterion-independent forces are consistent with weak counterion condensation at 100 mM ionic strength. Cycling the pH between 3 and 10 induces a reversible, two-fold increase in the range of steric repulsion, reflecting swelling of the adsorbed layer. Simulations reproduce this trend and reveal that swelling arises from a reduction in near-wall monomer density and redistribution of chain segments away from the surface, with counterion identity only weakly modulating film thickness at high acetylation degrees. These results establish pH, rather than counterion chemistry, as the main parameter controlling weak polyelectrolyte film architecture at charged interfaces.

[⊥] Now at W. L. Gore & Associates, Flagstaff, AZ, USA
[*] To whom correspondence should be addressed Gustavo S. Luengo (gluengo@rd.loreal.com) and Lionel Bureau (lionel.bureau@univ-grenoble-alpes.fr )

# Introduction

Surface modification by spontaneous adsorption of polyelectrolytes is at the heart of numerous applications ranging from the design of functional coatings to colloidal stabilization or lubrication [1]. These films, allowing to tailor surface properties, are particularly appealing for their responsiveness to parameters such as pH, ionic strength or counterion identity [2,3], which can affect the conformation of the surface-adsorbed chains. In this context, a central question is related to how these various parameters orchestrate and what is their respective weight in controlling the organization and response of adsorbed films of weak polyelectrolyte.

In cosmetic applications, particularly in hair care, charged polymers play a critical role in delivering desirable sensorial properties when they are effectively adsorbed onto the hair fiber. However, achieving stable polymer adsorption is challenging, especially under water-rinsing conditions such as those encountered during shampooing. This difficulty is further compounded by the intrinsic complexity of the hair surfaces, which is characterized by a predominantly negative surface charge. To address these challenges, highly charged synthetic polymers derived from petrochemical sources, such as poly(diallyldimethylammonium chloride) (PDADMAC) [4,5] in the case of hair care, have traditionally been employed. When incorporated in personal care formulations, assuring sustainability and environmental footprint is not negotiable and this has driven the industry to challenge the classical petrochemical based polymers and in many cases look for more eco-friendly bio-based or biodegradable substitutes [6]. Cationic polysaccharides have emerged as promising alternatives due to their natural origin and biodegradability. Among these, chitosan represents a notable example [7] with significant potential for sustainable cosmetic formulations [8,9].

Chitosans are typically sourced by hydrolysis of chitin found in the cell walls of crustaceans. Following the extraction process residual proteins can be found in the raw material that have the potential to provoke allergic reactions in certain individuals. This risk is mitigated when the chitosan is sourced elsewhere and particularly from mushroom origin [10]. Chitosan is a positively charged polysaccharide and therefore it has the potential to adsorb on negative charged surfaces as hair or skin, but in a lesser extent compared with strong charged molecules as PDADMAC. Structural modifications can be done to increase amphiphilicity and therefore increase charge separation and thereby to create chitosan derivatives that can adsorb on surfaces; however, extensive chemical derivatization, may compromise the classification of these materials as truly natural [11].

Since these chitosans are generally produced in their unprotonated amine form (i.e. free base), potential exists to modify the chitosan properties and performance by neutralizing the basic amine with acids to also create performant ingredients. This approach is preferable in many cases to product development of a new starting material. Two organic acids that are frequently used to neutralize chitosan are lactic acid and acetic acid yielding respectively chitosan lactate and chitosan acetate materials. The differences in terms of performance such as antimicrobial and drug delivery brought by the lactate and acetate counterions are documented in the literature [12].

Counterions of polyions play numerous critical roles in modifying many properties [13,14] such as solubility, viscosity, film mechanics, moisture retention, and polyion adsorption. They are, in part, the driving force for the binding of oppositely charged ligands [15] and the resulting electrostatic interactions can be easily tuned and controlled by adequately choosing the nature, charge density and ionic strength of counterions [16]. Chitosans are no different to other polyions in that many properties are strongly impacted by the choice of counterion [12,17]. Herein, we are particularly interested to see if these counterions can have a significant role in tuning the deposition and adsorption of chitosan at different pH.

Many experimental methods have been used to study polyion–counterion interactions such as light scattering, X-ray scattering, neutron scattering, small-angle X-ray scattering (SAXS), wide-angle X-ray scattering (WAXS), small-angle neutron scattering, neutron-spin echo spectroscopy, pulsed-field gradient nuclear magnetic resonance, dynamic light scattering, quartz crystal microbalance with dissipation (QCM-D), rheology, and nuclear Overhauser effect spectroscopy (NOESY) as well as EPR based techniques [15]. Other experimental methods such as d-QCM [18], ellipsometry [19], neutron reflectometry [20] are used to probe the deposition and interaction of polyelectrolytes at a solid interface. Furthermore, many computer simulations based on various coarse-grained and atomistic models in combination with molecular dynamics (MD) or Monte Carlo simulations are often used to study the dynamic and structural properties of polyelectrolytes [21,22]. Feeding such models is data generated from the forementioned techniques. Among these techniques, the Surface Force Apparatus (SFA) has proven to be particularly useful to determine the dynamics and equilibrium of polymer chains adsorbed from solution [23,24], in particular to obtain the interaction forces between two polymer-coated surfaces separated at a nm-level controlled distance, under quasi-static conditions. A scenario that can be compared, with not much difficulty, with molecular simulations.

In this work we present experimental and simulation results that explore the influence of the counterion and pH on the adsorption of chitosan. We demonstrate that, under high ionic strength conditions, pH, hence polymer ionization, mainly controls the conformation of adsorbed chains.

# Materials and methods

## Sample preparation

Chitosan acetate and chitosan lactate were prepared by dispersing chitosan (5g, Kitozyme reference Kiosmetine CSG) in deionized water (200mL), cooling to 5-10°C with an external ice bath followed by dropwise addition of DL-lactic acid (20g, Sigma-Aldrich reference 69785) or acetic acid (20g, Sigma-Aldrich reference 695902) under strong agitation. The resulting solutions were stirred vigorously at 5-10°C for 30 minutes then filtered through a glass-sintered filter. The filtrates were added dropwise to acetone (2L) and the resultant precipitates collected by vacuum filtration through Whatman Grade 4 filter paper, triturated twice with acetone (500mL) and then the solids washed a further three times with acetone (3x200mL) to remove excess lactic acid or acetic acid. The solids were vacuum dried at room temperature in a desiccator for 3 days. Chitosan acetate : 3.6g; Light brown powder. Chitosan lactate : 3.8g; Light brown powder.

The chitosan, chitosan acetate & chitosan lactate were analysed by Size Exclusion Chromatography using a OHpak SB-804 HQ column and acetic acid (0.3M) / ammonium acetate (0.1M) at pH 4.2 eluent to determine the molecular weight distribution. The molecular weight of the chitosan was Mw 24,685 & Mn 23,765. As expected, the molecular weights of chitosan acetate and chitosan lactate were not statistically different from the chitosan.

Chitosan was analysed by Nuclear Magnetic Resonance (1H) using D2O / 1% hydrochloric acid at 20% w/w chitosan to determine the degree of N-acetylation. The method is described elsewhere by Hirai et al. [25]. The degree of N-acetylation was determined to be 17%. As expected, the degree of N-acetylation for chitosan acetate and chitosan lactate were not statistically different from the chitosan.

## Surface Forces Apparatus

The Surface Forces Apparatus (SFA) was used to measure the interaction forces between mica surfaces adsorbed with chitosan acetate or chitosan lactate. We used a home-built SFA similar to the original Israelachvili design, which has been described previously [26–28]. To prepare the chitosan-coated surfaces, back-silvered mica was glued onto two glass cylinders (R ~ 2 cm) and immersed into a solution of 0.1 mg/mL chitosan acetate or chitosan lactate in 100 mM NaCl. After 30 minutes of adsorption, the surfaces were briefly rinsed with 100 mM NaCl and then installed into the SFA in a cross-cylinder geometry. One surface was installed on a stiff mount with the other surface on a spring. A schematic of the chitosan-adsorbed surfaces is shown in Figure 1. The SFA was filled with 100 mM NaCl, providing an infinite reservoir of electrolyte solution.

The interaction forces were then measured under quasi-static conditions (allowing 30 seconds of equilibration at every measured point) by multiple beam interferometry to measure the distance and spring deflection to measure the force. Forces are measured during approach and retract of the chitosan-coated surfaces. In the pH-controlled experiments, the adsorption occurred at pH ~ 3 or pH ~10 and then adjusted during the experiment by adding the appropriate amount of acid or base to the buffer in the reservoir of the SFA chamber. After adjusting pH in the middle of an experiment, equilibration was allowed for at least 30 minutes before measuring the forces again.

## Single-Chain-in-Mean-field (SCMF) simulations

This formalism is well suited to go beyond the study of equilibrium properties of PE formulations such that dynamics of response of the materials to a change in its environment can also be treated (response to an electric field, kinetics of *pH*- and salt-induced collapse/swelling of PE brushes…). It takes advantage of the Single-Chain-in-Mean-Field (SCMF) algorithm [29,30] that has been shown to successfully capture the relation between single-chain dynamics and the kinetics of the morphology in self-assembled polymers with complex architectures [31], but also fluctuations and correlations in the compositions. The SCMF scheme involves independent conformations of polymer chains submitted to fluctuating external background fields that mimic the instantaneous interaction of the polymers with its surrounding environment.

In such a framework, weak, compressible solution of PE are modelled within a coarse-grained particle-based approach, with soft, non-bonded interactions and where the solvent is treated implicitly through a third-order virial expansion of the equation-of-state (EoS) of the polymers [32,33]. This allows to reach experimentally relevant molecular weights at relatively low computational costs. We refer to [34] for details about the formalism but briefly, using a semi-grand canonical partition function in the framework of SCMF, the model includes the dissociated states of the polymers as an additional variable in the partition function, that will be sampled upon simulating by the SCMF procedure. Using a field-theoretic framework [35–37], the electrostatics is decoupled from the sampling and the corresponding Generalized-Poisson-Boltzmann equation independently solved between each sampling, given instantaneous distributions of charges and ions in the system. The key ingredient of the approach consists in decoupling the ions and the dissociation reaction (that are treated in a Self-Consistent-Field framework) from the polymer dynamics (that is treated in the SCMF framework) assuming local equilibrium of ions with the instantaneous conformations of the polymers. That is, averaging is performed over fluctuations of free ions via the SCMF sampling. We therefore assume free ions move considerably faster than other molecules in the solution.

In this study, Chitosan polymers are modelled as linear copolymers, each chain being characterized by the degree of polymerization, $Z_\alpha$, of a species $\alpha$, and by the segment length, $b_\alpha$. The volume fraction, $\phi_\alpha$, of a species in the chain is given by $\phi_\alpha = N_\alpha/N$, where $N$ is the degree of discretization of the polymer, and $\sum_\alpha \phi_\alpha = 1$. Typically, this will allow to address different degrees of acetylation, from $\phi_B = 0.2$ to $0.8$, where species *B* is here the Chitin and consequently *A* the charged groups of Chitosan (which we refer to CHI in the following). Polymers are discretized into $N = 100$ beads. Details about the model are provided in Appendix. In addition, Lactate or Acetate counterions are modelled as, coarse-grained, monomer beads, following the procedure described in the Appendix.

Finally, the simulation box is periodic in the lateral directions, $L_\parallel$, and with a bottom hard impenetrable wall that holds a surface charge equivalent to the one of mica, and a top wall at a distance $L_\perp$ from the bottom substrate. In this perpendicular direction, a top insulating air layer separates the polymer solution that wets the bottom substrates and the top wall. We refer to [34] for a sketch of the simulation setup.

# Results

## Intersurface forces depend on pH but not on counterion

To probe the adsorbed thin film structure of chitosan acetate and chitosan lactate, we first measured the interactions at neutral pH between chitosan films adsorbed on mica surfaces, used as a negatively charged substrate mimicking the surface of bleached or weathered hair fiber. Interactions were probed using a Surface Forces Apparatus (SFA) giving access to intersurface force vs separation distance, as sketched on Fig. 1.

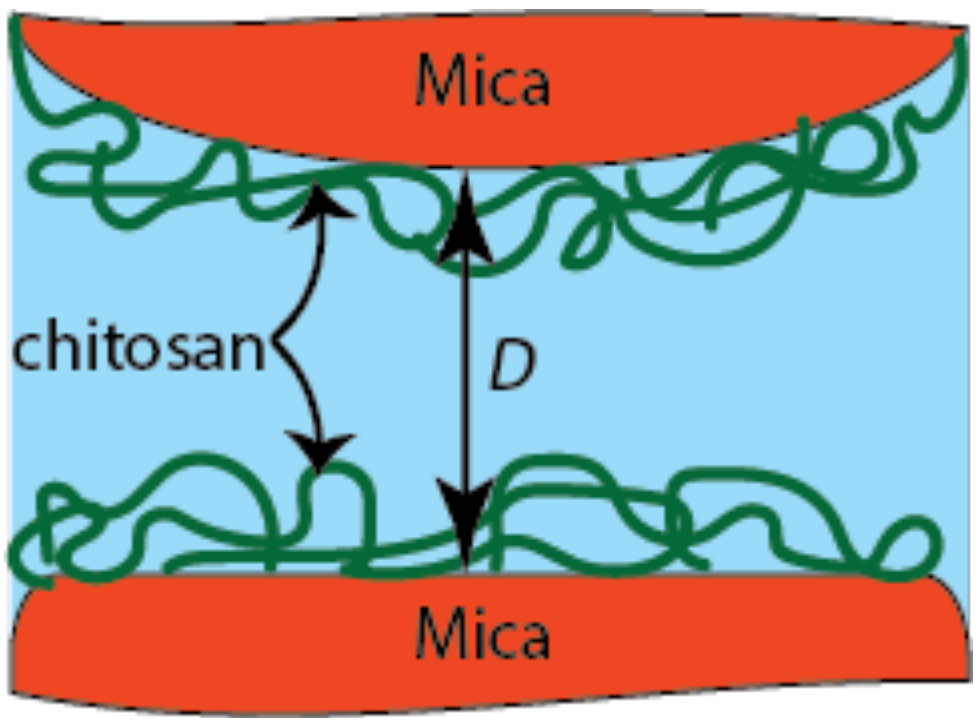

*Figure 1. Schematic of the experimental setup in the SFA. Chitosan is adsorbed on mica by the procedure described in the text. The distance D between the mica surfaces and the forces during approach and retract of the chitosan-coated surfaces are measured to characterize the adsorbed chitosan layer.*

Figure 2A displays the results measured at neutral pH for a few different experimental setups and contact points for chitosan acetate and chitosan lactate.

Similar repulsive forces are observed for acetate and lactate. The inset, which displays the data on a semi-log plot, shows nearly the same decay length for both acetate and lactate under neutral pH conditions. The best fit decay length for both acetate and lactate is about 1.7 nm, significantly larger than the Debye length for the ionic concentration of 100 mM NaCl (Debye length ~ 1 nm), indicating that the measured forces are primarily due to steric repulsion of the chitosan lactate or chitosan acetate chains protruding from the surface. Moreover, we observe significant repulsive forces starting around 12-15 nm, which is on the order of the Flory radius of the chitosan chains ($R_F \approx 15$ nm). This suggests that the polymer is adsorbed as coils with many attachment points on the surface. This is expected due to the cationic nature of the polymer backbone that can bind to the negatively charged sites on the mica surface. Additional support for the strong adsorption is indicated by the negligible hysteresis observed between the approach and retract measurements. This observation indicates that there are no significant rearrangements within the polymer layer due to the compression of the layer. There is slight variation of the compressed thickness at different contact points, which varies between 2-5 nm, but there is not a systematic difference between the two counterions for the compressed thickness.

Next, we examined the impact of pH on the chitosan lactate adsorbed surfaces. As shown in Figure 2B, we observe a large difference between the forces measured at pH 3 and pH 10. At pH 3, a short-range repulsion is measured, similar to the forces measured at neutral pH described above. Indeed, about the same decay length (1.7 nm) and compressed thickness (2 nm) is observed at pH 3. For pH 10, the forces become significantly longer ranged, with the decay length increasing to about 5 nm and the compressed thickness increasing to about 10 nm. Additionally, the difference is observed regardless of the starting condition; the layer swells upon increasing to pH 10 after adsorbing at pH 3 (red arrow, Figure 2B), and the layer contracts upon decreasing to pH 3 after adsorbing at pH 10 (black arrow, Figure 2B).

Similar to the neutral pH case, there is slight variation across the different experimental setups, and there is very little measured hysteresis at the low and high pH. At pH 10, significant repulsive forces are observed around 30-35 nm, as compared to about 15 nm at pH 3. This suggests that chitosan layers are more swollen at pH 10 than at pH 3 or 7.

Adjusting the pH should change the relative association/dissociation of the lactate counterion with the polymer backbone, as well as the fraction of protonated amine groups along the chains, and accordingly the polymer segment interaction with the mica surface. Therefore, it appears that increased association of the lactate counterion or deprotonation at higher pH results in less attractive segment interaction with the mica and a more extended chitosan thin film structure. To elucidate molecular level details of this process, we performed the numerical simulations described below.

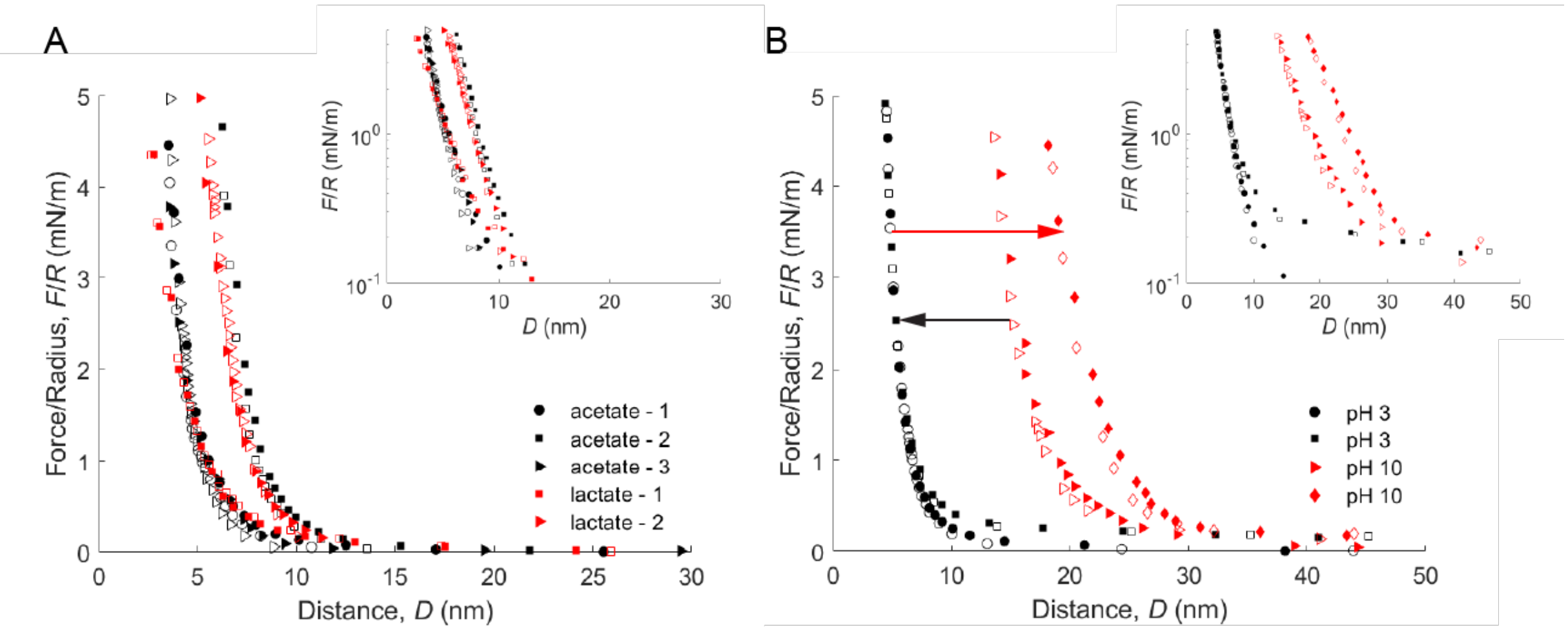

*Figure 2. SFA results measured at (A) neutral pH for chitosan acetate and chitosan lactate and (B) acidic and basic conditions for chitosan lactate. The closed points are measured during approach and the open points are measured during retract. The insets for each panel are the same data plotted on a semi-log scale. In (A), slight variation is observed at different contact points as indicated by the numbers in the legend. At least two experimental setups are displayed for each counterion. In (B), two separate experiments are shown. The red arrow represents chitosan lactate adsorbed at pH 3 and then adjusted to pH 10 during the experiment, while the black arrow represents chitosan lactate adsorbed at pH 10 and then adjusted to pH 3 during the experiment.*

## Chitosan adsorption is pH- and acetylation-dependent

Experimental results are complemented by numerical simulations using a recently developed formalism [34] that can capture the main features of weak acidic and basic polyelectrolytes (PE) as a function of buffer *pH*, ionic strength and molecular structures of the species, under various geometries. We use such a formalism to simulate the adsorption of statistical chains where amine and acetylated groups are randomly distributed, which is relevant for comparison with experiments.

In Fig. 3(a) and (b), we present the laterally averaged number density profiles of adsorbed layers, as a function of the distance to the bare substrate, $r_{\perp}$, for statistical chitosan systems with lactate counterion, at *pH3* and *pH11* and for different acetylation degree $\phi_B$. We plot the profiles for each species of chitosan, namely acetylated and aminated species, along with the counterion density profile.

At pH 3, all density profiles present a main peak located at a distance from the surface lying between 1 and 1.5 times the Flory radius ($R_{eo}$) of the chains. This peak is followed, for $\phi_B \leq$ $60\%$, by a monotonous decay to zero. In contrast we note that for $\phi_B = 80\%$ the profile for acetyl groups exhibits secondary peaks at 3.5 and 5.5$R_{eo}$, suggesting a multilayer structure. While the profiles for acetyl and amine groups are symmetrical for $\phi_B$=40 and 60% (i.e. the profile for amines at 40% is similar to that for acetyl groups at 60% and vice versa), it is not the case for 20 and 80%, which further points to a difference in layer structure at 80% acetylation degree.

At pH 11, density profiles are seen to be symmetrical, with the density of amines at $\phi_B$=20 and 40% roughly following the same profile as that of acetyl groups at 80 and 60%. All profiles exhibit a maximum at about 1-1.5$R_{eo}$ from the surface, followed by a broad shoulder decaying slowly to zero.

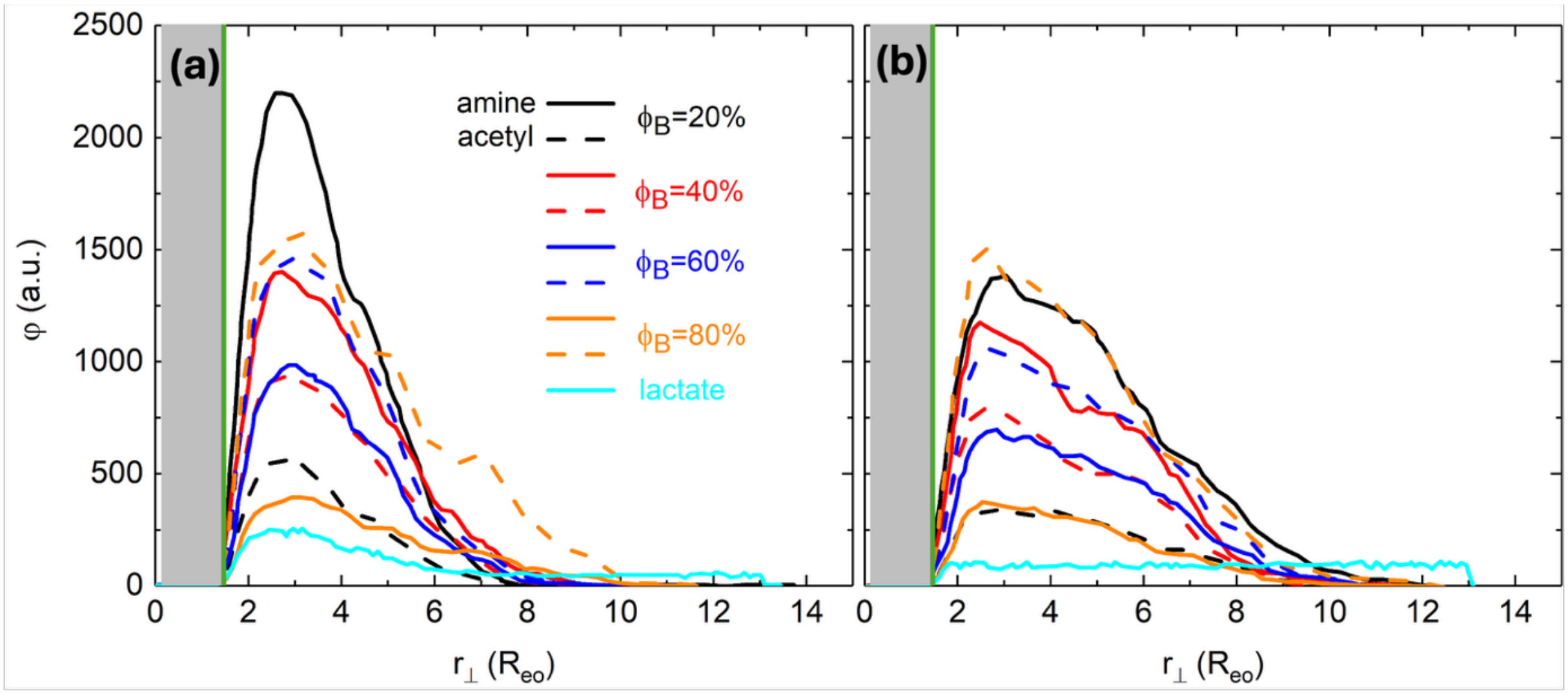

*Figure 3 – Number density profiles perpendicularly to the bare surface (represented as the vertical green line), as a function of acetylation degree, $\phi_B$, for **(a)**, stat-chitosan at pH3 and **(b)**, stat-chitosan at pH11. Dashed lines are profiles for acetyl groups along the polymers, whereas full lines represent deacetylated species.*

In order to compare with SFA experiments, we now focus on the effect of pH on the density profiles for $\phi_B = 20\%$. As illustrated in figure 4, we observe that an increase in pH leads to a decrease of the main peak near the surface, along with the appearance of a shoulder after the peak, followed by a slow decay. The density profile at pH 11 is seen to extend further away from the surface compared to pH 3.

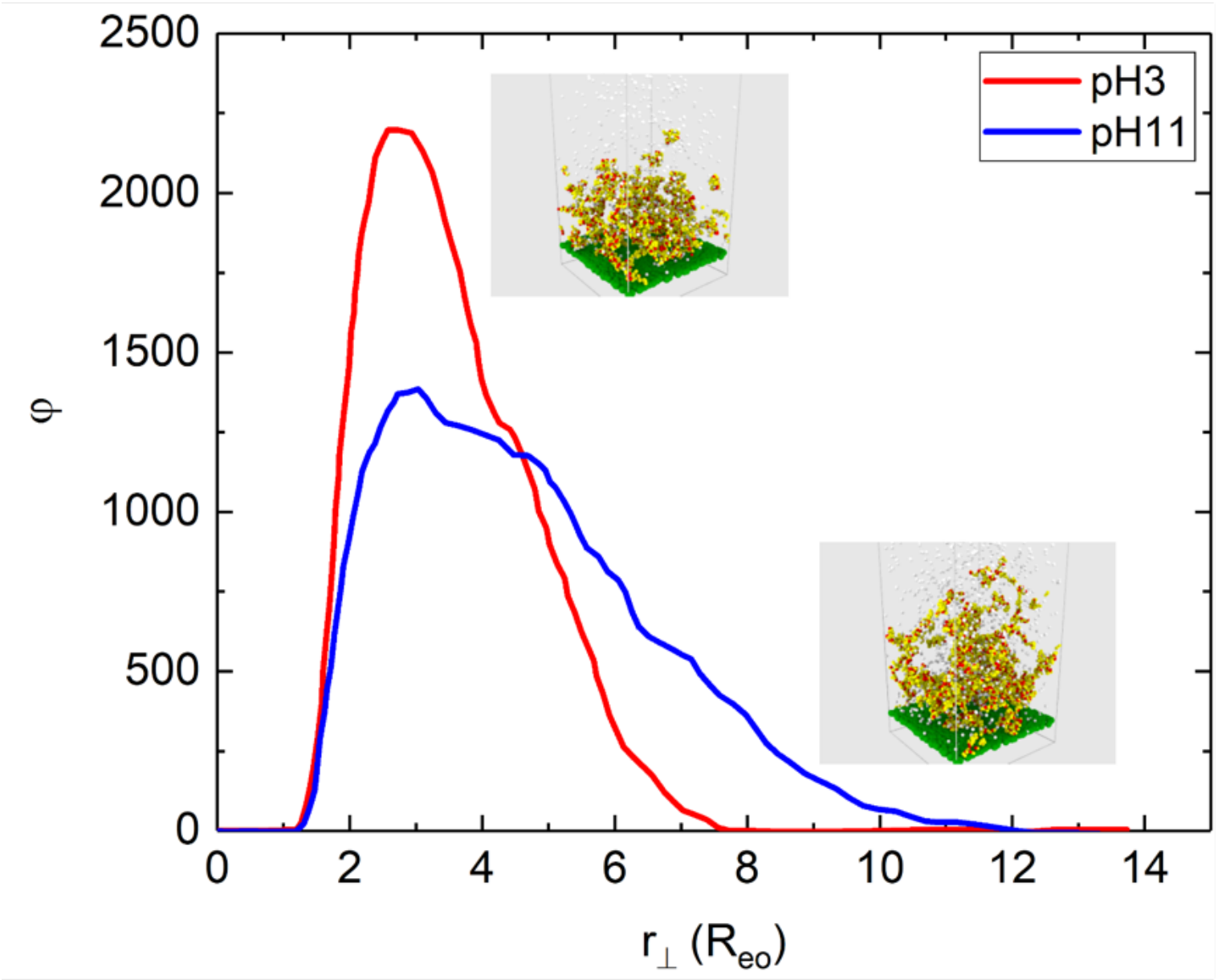

*Figure 4 – Number density profiles of amine groups, for $\phi_B = 20\%$, at pH3 and pH11. Insets are snapshots of the chitosan layers under both pH conditions.*

To get more quantitative results, we compute the average height, $\langle H \rangle$, of the polymer film formed at the surface. It is defined as the first moment of the number density profiles $\varphi(\mathrm{r}_\perp) = L_\parallel^{-2} \int \mathrm{d}\,\mathbf{r}_\parallel \rho(\mathbf{r}_\parallel, \mathrm{r}_\perp)$, namely

$$\langle H \rangle = \frac{2 \int \mathrm{r}_\perp \varphi(\mathrm{r}_\perp) \mathrm{d}\mathrm{r}_\perp}{\int \varphi(\mathrm{r}_\perp) \mathrm{d}\mathrm{r}_\perp} \qquad (1)$$

where the factor 2 ensures $\langle H \rangle$ reduces to the layer thickness for a step-like density profile. Seemingly, we may use the per-species definition $\langle H_\alpha \rangle$ where the number densities are reduced to a species $\alpha$.

In Fig. 5a, we plot the average film thickness, computed from Eq.(1), as a function of *pH* and acetylation degree, $\phi_B$, for lactate counterions. The average film thickness confirms the trend observed in Fig.4 for the density profiles, with a swelling of the layer upon increasing the pH, for $\phi_B \leq 60\%$. We observe however that the mean thickness is not affected by the pH for the acetylation degree of 80%. A qualitatively similar trend is observed for acetate as the counterion (Fig.5b).

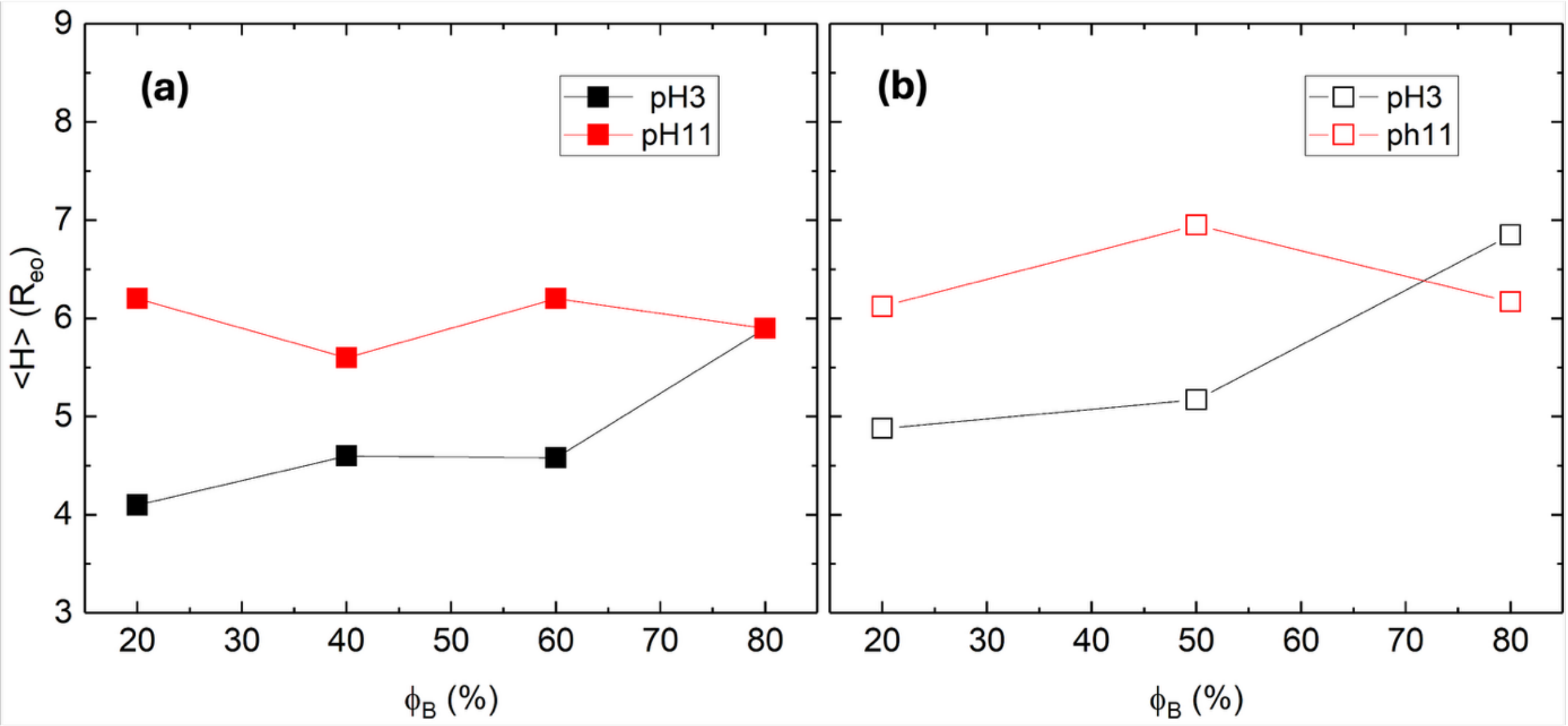

*Figure 5 – pH-dependence of average film thickness of stat-chitosan films as a function of acetylation degree, $\phi_B$, and in association with either lactate (a) or acetate (b) counterions.*

# Discussion

The repulsive forces observed by SFA between surfaces incubated with chitosan solutions are consistent with previous experiments [38,39]. In agreement with such studies, the range of repulsion is found to be on the order of the Flory radius of the chains, indicating that a macromolecular layer is adsorbed on the surfaces, with chain loops or tails protruding from the surface up to a distance comparable with the unperturbed size of the chains in solution.

The range of repulsive forces is observed to be independent of the counterion. This is very likely due to the low level of anion association to the chitosan chains in our experimental conditions where salt is added at 100mM. The fraction of bound counterions, $\theta$, can be estimated using the theory proposed by Bertolotto et al [40], extending Manning’s theory to finite ionic strength: $\theta = 1/z - (e^{b\kappa} - 1)/(bz\kappa\xi)$, with $z$ the counterion valency, $b$ the distance between charged monomers, $\kappa$ the inverse of the Debye length, and $\xi = e^2/(4\pi\varepsilon_r\varepsilon_0 k_B T b)$ the adimensional charge density. Taking $b = 0.5$ nm, $\kappa^{-1} \approx 1\ nm$, $z = 1$, we get $\xi \approx 1.48$ in water at room temperature, leading to $\theta \approx 12\%$. This means that almost 90% of the counterions are released in the bulk of the solution and do not stay associated to the chitosan chains. Under such conditions it is therefore not surprising that intersurface forces are insensitive to anion type, as the low level of condensation of the latter probably results in no significant change in chain conformation or stiffness.

On the other hand, the range of repulsive forces is found to increase significantly when increasing the pH from 3 to 10. This suggests a change in conformation of the adsorbed chains, whereby increasing the pH results in a swelling of the adsorbed layers.

Our numerical study is in qualitative agreement with the SFA measurements and provides further details about the state of the adsorbed layer. The density profiles shown on Fig. 3 all exhibit a peak at a distance from the surface of about the Flory radius of the chains, which points at the presence of near wall monolayer. Such a layer is moreover very likely to be adsorbed on the surface, as indicated by the absence of near wall depletion and the finite densities measured at the wall position, irrespective of pH and degree of acetylation, as shown on Fig. 6 below.

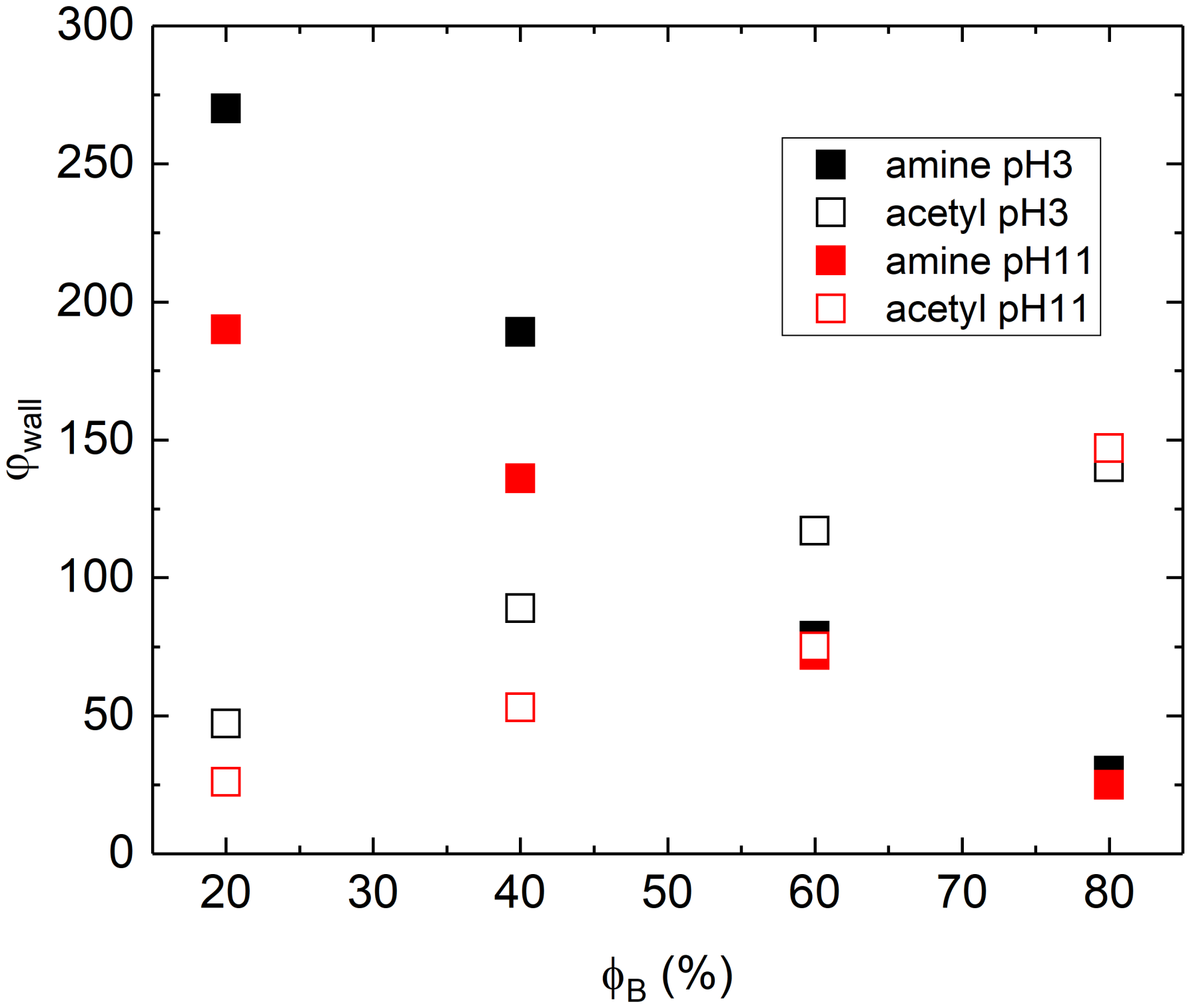

*Fig. 6 – Density of amines and acetyl species at the wall position as a function of $\phi_B$, at pH 3 and 11.*

Fig. 6 further shows that upon increasing the acetylation degree, the number of amine groups in contact with the surface decreases and the number of acetylated monomers increases, while the effect of increasing the pH is to decrease both the number amines and acetylated monomers in contact with the wall.

From the average layer thickness displayed on Fig. 5, we observe a swelling of the simulated layer upon increasing the pH, in qualitative agreement with SFA measurements. Still, it is important to note that the average thicknesses are computed from density profiles which account for monomers from all the chains present in the simulation box, and not only chains in contact with the surface. This explains why the average thicknesses computed from the numerical simulations are several times the Flory radius, in contrast with SFA measurements which have been performed after rinsing, and probe only the irreversibly adsorbed macromolecules. This prevents a direct quantitative comparison between experiments and numerics. In addition, the pH-induced swelling observed in the simulations can arise from different contributions: (i) a change in conformation of the adsorbed chains, (ii) a full desorption of some chains upon a pH increase, and (iii) a change in conformation of the non-adsorbed chains. It is challenging to estimate the importance of these various contributions, and it is likely that part of the apparent swelling is due to chain desorption at high pH. However, we can propose the following qualitative picture: from Fig. 4, we observe that the main density peak is still visible at pH 11, at the same distance from the surface but with a lower magnitude. This indicates that the near-wall layer is less dense under basic conditions. The decrease of the wall density at high pH, as shown on Fig. 6, further indicates that the number of monomers in contact with the surface is smaller at high pH. Overall, this points to the fact that there is still a polymer layer adsorbed at pH 11, displaying a lower density and less anchored monomers compared to pH 3. Moreover, the buildup of a shoulder next to the main peak at pH 11, as seen on Fig. 4, suggests that a fraction of the monomers from the adsorbed chains has moved away from the surface. Taken together, these points therefore suggest that there is a swelling of the adsorbed layer when the pH is increased from 3 to 11, as seen in the SFA experiments.

Despite we observe that the choice of counterion between lactate and acetate has no net effect on the repulsive forces observed on the deposited chitosan, it might still have a small influence at high degrees of acetylation (as computed in Fig.5b), a situation in which the polymer is less sensitive to pH changes and even a potential inversion (lower thickness at high pH). Further experiments will be necessary to confirm this computed effect.

In other words, higher pH’s can increase the effective thickness of adsorbed chitosan regardless of the counterion at degrees of acetylation typical of commercially available chitosan. Chitosan typically exhibits a degree of acetylation in the range of 0.05–0.4 (corresponding to a degree of deacetylation of 60–95%), with most commercial samples falling within 0.15–0.35 [41].

# Conclusion

Our combined SFA and SCMF study establishes that, at high ionic strength, the interfacial organization of an adsorbed film of chitosan is governed primarily by pH rather than by the nature of the associated counterion.

We show experimentally that cycling pH between 3 and 10 induces a reversible two-fold change in the range of steric repulsion between chitosan-coated surfaces. Our simulations further show that this effect stems from a redistribution of monomers away from the substrate (swelling) and a lowering of near-wall segment density at high pH. In contrast, exchanging acetate for lactate counterions leaves the measured force profiles unchanged. This is consistent with a low degree of counterion condensation at high ionic strength, which thus strongly limits the effect of associated acetate or lactate anions on chain conformation.

The present study deepens the fundamental understanding of chitosan adsorption established from previous works. In their pioneer SFA study, Claesson and Ninham [42] have demonstrated that at low ionic strength (<2mM), chains adsorb essentially flat on the charged substrate at pH 3, while the formation of small protruding loops increases the layer thickness at pH>8. We show here that such a pH-induced swelling is retained at an ionic strength of 100mM where strong screening of electrostatic interactions is at play: irrespective of pH, chitosan chains adsorb mainly as 3D coils, creating a layer extending roughly up to their Flory radius from the surface, in agreement with a recent study from our group [39], while its exact thickness is still controlled by pH via a change in monomer density profile.

More recently, Tiraferri et al [43] have used ellipsometry to characterize the change in thickness of chitosan layers adsorbed onto silica surfaces at various ionic strength. The authors also observed an increase in layer thickness when the pH during adsorption was changed from 3 to 8. This was interpreted as the adsorption of larger chitosan aggregates at higher pH, and Tiraferri et al concluded that the structure of the adsorbed chitosan layer could be tailored by changing the adsorption conditions. Here we go beyond and show that the structure of the chitosan layer can be tuned, after adsorption, by changing the pH in situ.

Table 1. Context of our study versus previous ones (see discussion in the text)

| **Study** | **Method** | **Main conclusion** |
| --- | --- | --- |
| Claesson & Ninham (1992) [42] | SFA | pH-dependent adsorption at low ionic strength |
| Tiraferri et al. (2014) [43] | Ellipsometry | adsorption thickness depends on pH during deposition |
| Bureau et al. (2025) [39] | SFA | adsorbed chitosan coils in salted medium |
| Present work | SFA + SCMF | pH dominates layer structure while acetate/lactate counterions have negligible effect at high ionic strength |

Overall, our work provides a unified picture linking molecular-scale interactions, polymer conformation, and macroscopic interfacial forces, and establishes pH as a key parameter to tune chitosan intrinsic affinity for a substrate (see Table 1). This offers a route to rationalize the behavior of functional coatings created by adsorption of weak polyelectrolytes onto charged substrates, particularly in situations where high ionic strength is unavoidable, such as for drug delivery systems, water-treatment membranes or biomaterial coatings. These results demonstrate that under high ionic-strength conditions the structure of adsorbed weak-polyelectrolyte films is controlled primarily by polymer ionization rather than by specific acetate/lactate counterion effects.

From an cosmetic perspective, the ability of chitosan layers to reversibly swell or contract in response to such pH variations provides a mechanism to tune attributes, such as lubrication, softness, and coating lasting on hair or skin. For instance, an expanded polymer layer at higher pH may enhance softness and reduce friction between fibers, while a more compact structure at lower pH may promote stronger adhesion and durability of the deposited film. Shampoo or cleanser products are directly concerned as they are exposed to dynamic pH environments, from mildly acidic formulations to near-neutral or slightly basic conditions during rinsing that can promote a particular polymer conformation optimal for hair manageability, skin smoothness, etc. Importantly, such tunability can be achieved without resorting to extensive chemical modification of the polymer backbone, thereby preserving its natural origin. Adjusting formulation parameters such as pH and ionic environment (classical parameters used in formulation) remain a practical strategy to control deposition behavior and interfacial properties.

The perspectives of this study are, on the experimental side, extending the investigation to more complex substrates representative of real biological surfaces (e.g., keratin fibers or skin mimics. On the modeling side, distinguishing between true conformational swelling and partial desorption at high pH remains an important challenge. More broadly, exploring the interplay between degree of acetylation, molecular weight, and multivalent ions could enable finer control of adsorption and film mechanics.

# Conflict of Interest

G.S.L, A.G and F.L are employees of L’OREAL engaged in research activities

# References

[1] I. Szilagyi, G. Trefalt, A. Tiraferri, P. Maroni, and M. Borkovec, Polyelectrolyte adsorption, interparticle forces, and colloidal aggregation, Soft Matter **10**, 2479 (2014).

[2] F. Hegaard and E. Thormann, Influence of Ionic Strength and Specific Ion Effects on Polyelectrolyte Multilayer Films with pH-Responsive Behavior, Langmuir **39**, 5012 (2023).

[3] J. Zhang, R. Kou, and G. Liu, Effect of Salt Concentration on the pH Responses of Strong and Weak Polyelectrolyte Brushes, Langmuir **33**, 6838 (2017).

[4] C. J. Thompson, N. Ainger, P. Starck, O. O. Mykhaylyk, and A. J. Ryan, Shampoo Science: A Review of the Physiochemical Processes behind the Function of a Shampoo, Macromol. Chem. Phys. **224**, 2200420 (2023).

[5] S. Llamas, E. Guzmán, N. Baghdadli, F. Ortega, C. Cazeneuve, R. G. Rubio, and G. S. Luengo, Adsorption of poly(diallyldimethylammonium chloride)—sodium methyl-cocoyl-taurate complexes onto solid surfaces, Colloids Surf. Physicochem. Eng. Asp. **505**, 150 (2016).

[6] G. S. Luengo, H. Tanner, J. L’Haridon, J. Portal, F. Leonforte, F. Deswarte, S. Chodorowski, and M. Philippe, Polymers and the eco-design transformation. A cosmetic perspective, Green Mater. (2025).

[7] C. P. Jiménez-Gómez and J. A. Cecilia, Chitosan: A Natural Biopolymer with a Wide and Varied Range of Applications, Molecules **25**, 3981 (2020).

[8] I. Aranaz, N. Acosta, C. Civera, B. Elorza, J. Mingo, C. Castro, M. Gandía, and A. Heras Caballero, Cosmetics and Cosmeceutical Applications of Chitin, Chitosan and Their Derivatives, Polymers **10**, 213 (2018).

[9] K. S. Kim, D. W. Jeon, J. J. Kim, and B. T. Ahn, Physical Property of Hair Fiber Treated with Chitosan, J. Fash. Bus. **11**, 51 (2007).

[10] I. C. G. Sousa et al., Sustainable Extraction and Multimodal Characterization of Fungal Chitosan from Agaricus bisporus, Foods **14**, 2785 (2025).

[11] E. D. Freitas, C. F. Moura Jr., J. Kerwald, and M. M. Beppu, An Overview of Current Knowledge on the Properties, Synthesis and Applications of Quaternary Chitosan Derivatives, Polymers **12**, 2878 (2020).

[12] M. C. Bonferoni, G. Sandri, S. Rossi, F. Ferrari, and C. Caramella, Chitosan and its salts for mucosal and transmucosal delivery, Expert Opin. Drug Deliv. **6**, 923 (2009).

[13] R. H. Chen, W. C. Lin, and J. H. Lin, Effects of pH, ionic strength, and type of anion on the rheological properties of chitosan solutions, Acta Polym. **45**, 41 (1994).

[14] L. D. S. Soares, R. B. Perim, E. S. De Alvarenga, L. D. M. Guimarães, A. V. N. D. C. Teixeira, J. S. D. R. Coimbra, and E. B. De Oliveira, Insights on physicochemical aspects of chitosan dispersion in aqueous solutions of acetic, glycolic, propionic or lactic acid, Int. J. Biol. Macromol. **128**, 140 (2019).

[15] D. Hinderberger, H. W. Spiess, and G. Jeschke, Probing How Counterion Structure and Dynamics Determine Polyelectrolyte Solutions Using EPR Spectroscopy, Appl. Magn. Reson. **37**, 657 (2010).

[16] J.-E. Potaufeux, J. Odent, D. Notta-Cuvier, F. Lauro, and J.-M. Raquez, A comprehensive review of the structures and properties of ionic polymeric materials, Polym. Chem. **11**, 5914 (2020).

[17] S. Suryani, A. Chaerunisaa, I. M. Joni, R. Ruslin, V. Aspadiah, A. Anton, A. Sartinah, and L. O. A. Ramadhan, The Chemical Modification to Improve Solubility of Chitosan and Its Derivatives Application, Preparation Method, Toxicity as a Nanoparticles, Nanotechnol. Sci. Appl. **Volume 17**, 41 (2024).

[18] G. S. Luengo, E. Guzman, L. Fernández-Peña, F. Leonforte, F. Ortega, and R. G. Rubio, *Interaction of Polyelectrolytes and Surfactants on Hair Surfaces. Deposits and Their Characterization*, in *Surface Science and Adhesion in Cosmetics*, edited by K. L. Mittal and H. S. Bui, 1st ed. (Wiley, 2021), pp. 401–449.

[19] N. K. Dimitrova, M. T. Georgiev, and S. E. Anachkov, Optimizing Lubricant Deposition on Hair-like Substrates Using Cationic Polymer/Anionic Surfactant Complexes, Langmuir **41**, 17494 (2025).

[20] S. Cozzolino, P. Gutfreund, A. Vorobiev, A. Devishvili, A. Greaves, A. Nelson, N. Yepuri, G. S. Luengo, and M. W. Rutland, Mimicking the hair surface for neutron reflectometry, Soft Matter **20**, 7634 (2024).

[21] K.-H. Shen, M. Fan, and L. M. Hall, Molecular Dynamics Simulations of Ion-Containing Polymers Using Generic Coarse-Grained Models, Macromolecules **54**, 2031 (2021).

[22] T. Rajpersaud, S. Tabandeh, L. Leon, and S. M. Loverde, Molecular Dynamics Simulations of Polyelectrolyte Complexes, Biomacromolecules **25**, 1468 (2024).

[23] D. W. Lee, C. Lim, J. N. Israelachvili, and D. S. Hwang, Strong Adhesion and Cohesion of Chitosan in Aqueous Solutions, Langmuir **29**, 14222 (2013).

[24] J. N. Israelachvili, *Intermolecular and Surface Forces* (Elsevier, 2011).

[25] A. Hirai, H. Odani, and A. Nakajima, Determination of degree of deacetylation of chitosan by 1H NMR spectroscopy, Polym. Bull. **26**, 87 (1991).

[26] J. N. Israelachvili and G. E. Adams, Measurement of forces between two mica surfaces in aqueous electrolyte solutions in the range 0–100 nm, J. Chem. Soc. Faraday Trans. 1 Phys. Chem. Condens. Phases **74**, 975 (1978).

[27] C. Gruget, O. Bello, J. Coleman, S. S. Krishnakumar, E. Perez, J. E. Rothman, F. Pincet, and S. H. Donaldson, Synaptotagmin-1 membrane binding is driven by the C2B domain and assisted cooperatively by the C2A domain, Sci. Rep. **10**, 18011 (2020).

[28] C. Gruget, J. Coleman, O. Bello, S. S. Krishnakumar, E. Perez, J. E. Rothman, F. Pincet, and S. H. Donaldson, Rearrangements under confinement lead to increased binding energy of Synaptotagmin-1 with anionic membranes in $Mg^{2+}$ and $Ca^{2+}$, FEBS Lett. **592**, 1497 (2018).

[29] M. Müller and G. D. Smith, Phase separation in binary mixtures containing polymers: A quantitative comparison of single-chain-in-mean-field simulations and computer simulations of the corresponding multichain systems, J. Polym. Sci. Part B Polym. Phys. **43**, 934 (2005).

[30] K. Ch. Daoulas and M. Müller, Single chain in mean field simulations: Quasi-instantaneous field approximation and quantitative comparison with Monte Carlo simulations, J. Chem. Phys. **125**, 184904 (2006).

[31] K. Ch. Daoulas, M. Müller, J. J. De Pablo, P. F. Nealey, and G. D. Smith, Morphology of multi-component polymer systems: single chain in mean field simulation studies, Soft Matter **2**, 573 (2006).

[32] J. Wang and M. Müller, Microphase Separation of Diblock Copolymer Brushes in Selective Solvents: Single-Chain-in-Mean-Field Simulations and Integral Geometry Analysis, Macromolecules **42**, 2251 (2009).

[33] J. Wang and M. Müller, Microphase Separation of Mixed Polymer Brushes: Dependence of the Morphology on Grafting Density, Composition, Chain-Length Asymmetry, Solvent Quality, and Selectivity, J. Phys. Chem. B **113**, 11384 (2009).

[34] F. Léonforte, U. Welling, and M. Müller, Single-chain-in-mean-field simulations of weak polyelectrolyte brushes, J. Chem. Phys. **145**, 224902 (2016).

[35] A.-C. Shi and J. Noolandi, Theory of inhomogeneous weakly charged polyelectrolytes, Macromol. Theory Simul. **8**, 214 (1999).

[36] E. H. Feng, W. B. Lee, and G. H. Fredrickson, Supramolecular Diblock Copolymers: A Field-Theoretic Model and Mean-Field Solution, Macromolecules **40**, 693 (2007).

[37] Q. Wang, T. Taniguchi, and G. H. Fredrickson, Self-Consistent Field Theory of Polyelectrolyte Systems, J. Phys. Chem. B **108**, 6733 (2004).

[38] N. Kampf, U. Raviv, and J. Klein, Normal and Shear Forces between Adsorbed and Gelled Layers of Chitosan, a Naturally Occurring Cationic Polyelectrolyte, Macromolecules **37**, 1134 (2004).

[39] L. Bureau, S. Trouille, and G. S. Luengo, Surface Forces and Frictional Properties of Adsorbed Biobased Cationic Polysaccharide Thin Films in Salted Aqueous Medium, Langmuir **41**, 20544 (2025).

[40] J. A. Bertolotto and J. P. Umazano, Counterion condensation theory for finite polyelectrolyte and salt concentrations, J. Phys. Condens. Matter **34**, 354003 (2022).

[41] I. Aranaz, A. R. Alcántara, M. C. Civera, C. Arias, B. Elorza, A. Heras Caballero, and N. Acosta, Chitosan: An Overview of Its Properties and Applications, Polymers **13**, 3256 (2021).

[42] P. M. Claesson and B. W. Ninham, pH-dependent interactions between adsorbed chitosan layers, Langmuir **8**, 1406 (1992).

[43] A. Tiraferri, P. Maroni, D. Caro Rodríguez, and M. Borkovec, Mechanism of Chitosan Adsorption on Silica from Aqueous Solutions, Langmuir **30**, 4980 (2014).

# The influence of counterion and pH on the structure of adsorbed chitosan at high ionic strength

Steven Donaldson[1,⊥], Lionel Bureau[2,*], Fabien Leonforte[3], Andrew J. Greaves[3] and Gustavo S. Luengo[3,1]

[1]Département de Physique, Ecole Normale Supérieure, PSL Research University, CNRS
24 rue Lhomond, 75005 Paris, France
[2] Université Grenoble Alpes, CNRS, LIPhy, 38000 Grenoble, France
[3]L’OREAL Research and Innovation, Aulnay sous Bois, France

# Supporting information

## SCMF – Coarse-graining Procedure

The polymers, composed of chitin and deacetylated chitosan, are discretized into $N_\alpha$ effective interaction centers, as well as Acetate and Lactate counterions, where α denotes the molecule species. The connectivity along the polymer backbone gives rise to a Gaussian statistic on large length-scales, and is modelled by a discretized Edwards Hamiltonian:

$$\beta H_b[\mathbf{r}(s)] = \sum_\alpha \sum_{i=1}^{n_\alpha} \sum_{s=1}^{N_\alpha - 1} \frac{3(N_\alpha - 1)}{2R_{eo}^2(\alpha)} \left[ r_{\alpha,i}(s+1) - r_{\alpha,i}(s) \right]^2 \qquad \text{(A1)}$$

where $r_{\alpha,i}(s)$ is the coordinate of the $s^{th}$ segment of a polymer *i* for a species α, and β is the inverse temperature. The total amount of polymers in the system is denoted $n = \sum_\alpha n_\alpha$, and we note $R_{eo}^2(\alpha)$ the mean square end-to-end distance of the unperturbed Gaussian chain of species α in the melt.

In the model, we require both the molecular volume, $v_\alpha$, and the average end-to-end distance of each species to be preserved upon coarse-graining. The molecular volume is related to the experimental monomer number density, $\rho_{0(\alpha)}^{exp}$, in the pure phase and the experimental number of repeat units, $N_\alpha^{exp} = M_{w(\alpha)} / \mathcal{M}_{w(\alpha)}$, which is the ratio of the molecular weights of the polymer to the molecular mass of the chemical repeated units. Hence, we have $v_\alpha = N_\alpha^{exp} / \rho_{0(\alpha)}^{exp}$. We give in Tab.A1 the relevant parameters needed for constructing the model.

| | Chitosan | Chitin | Acetate | Lactate |
|---|---|---|---|---|
| $\rho_{0(\alpha)}^{\mathrm{exp}}$ [$g/cm^3$] | 1.3744 | 1.3744 | 1.4 | 1.209 |
| $\mathcal{M}_{\mathrm{w}(\alpha)}$ [g/mol] | 161.15 | 203.1925 | 59.044 | 90.08 |
| $\mathrm{b}_{\alpha}^{\mathrm{exp}}$ [nm] | 0.515 | 0.515 | 0.55 | 0.9 |
| $\varepsilon_{\mathrm{p}(\alpha)}$ [$\varepsilon_0$] | 2.9 | 2.9 | 17.12 | 19.4 |

[⊥] Now at W. L. Gore & Associates, Flagstaff, AZ, USA
[1] To whom correspondence should be addressed Gustavo S. Luengo (gluengo@rd.loreal.com) and Lionel Bureau (lionel.bureau@univ-grenoble-alpes.fr )

| | | | | |
|---|---|---|---|---|
| $pK_a$ | 6.5 | | 4.5 | 3.86 |
| $\delta_{(\alpha)}$ [$J^{1/2}/cm^{3/2}$] | 43.06 | 41.15 | 36 | 53.7 |

**Table A1.** Experimental parameters used for building the numerical model. See details in the text.

The coarse-graining procedure (CG) consists in discretizing the polymer chains in beads of effective volume larger than the corresponding fully-discretized polymer chain. In the following, we map 2 repeated units into one, coarse-grained, interaction center and for chitosan, the chains are then modelled by $N_{CHI}^{CG} = 100$ beads. The discretization leads to a rescaling of the statistical segment length $(b_{CHI}^{CG})^2 = R_{eo}^2(CHI)/(N_{CHI}^{exp}/2)$. All these parameters are important, because they will also modify the way beads interact each other and with the implicit solvent.

## SCMF – Implicit Solvent Formalism

In addition to the connectivity of the molecules, non-bonded interactions are considered in the framework of a local density functional $\mathcal{F}_{nb}[\{\rho_\alpha(\mathbf{r})\}]$. The solvent is therefore not treated explicitly, and the polymers interact with their environment through effective potentials that are obtained by integrating out the degrees of freedom of the solvent particles. This approach has been shown to be computationally efficient for simulating polymer films with complex architectures [ *K. Ch. Daoulas and M. Müller, Polymer-Tethered Biomolecular Lipid Membranes, Adv. Polym. Sci. 224, 43-85 (2010)* ] and compressible polymer brushes [1,2], and is well suited in the basis of a coarse-grained description of the bonded interactions as given by Eq. (A1). In the following, we make use of a third-order virial expansion of the EoS

$$\frac{pR_{eo}^3}{k_BT} = \frac{\rho_{0(\alpha)}}{\phi_\alpha} + \frac{v_{\alpha\alpha}}{2}\rho_{0(\alpha)}^2 + \frac{2w_{\alpha\alpha\alpha}}{3}\rho_{0(\alpha)}^3 \qquad \text{(A2)}$$

where $\phi_\alpha$ is the weight fraction of species *α,* to characterize the non-bonded interactions of the molecules, which takes the form

$$\mathcal{F}_{nb}[\{\rho_\alpha(\mathbf{r})\}] = \iiint \frac{d\mathbf{r}}{R_{eo}^3}\left(\frac{1}{2}\sum_{\alpha,\beta} v_{\alpha\beta}\rho_\alpha(\mathbf{r})\rho_\beta(\mathbf{r}) + \frac{1}{3}\sum_{\alpha,\beta,\gamma} w_{\alpha\beta\gamma}\rho_\alpha(\mathbf{r})\rho_\beta(\mathbf{r})\rho_\gamma(\mathbf{r})\right) \qquad \text{(A3)}$$

where $\rho_\alpha(\mathbf{r})$ is the local number density of polymer species, *α*, in a volume $R_{eo}^3$ defined as

$$\rho_\alpha(\mathbf{r}) = \frac{R_{eo}^3}{N}\sum_{i=1}^{n_\alpha}\sum_{s=1}^{N_\alpha}\delta\left[\mathbf{r} - \mathbf{r}_{\alpha,i}(s)\right] \qquad \text{(A4)}$$

In Eq.(A3), $v_{\alpha\beta}$ and $w_{\alpha\beta\gamma}$ correspond to the second- and third-order virial coefficients, respectively. For instance, the solvent-mediated self-interaction coefficient, $v_{\alpha\alpha}$, is related to the Flory-Huggins (FH) parameter of each species with the solvent, *S*, via the relation $\chi_{\alpha S}(T) = (1 - \left(\frac{\nu_\alpha^2}{\nu_S}\right) v_{\alpha\alpha}(T))/2$, which drives to the determination of the coefficients $v_{\alpha\alpha}$ and $w_{\alpha\alpha\alpha}$ from the EoS of Eq.(A2). Values of the FH parameters used for building the model are given in Tab.A2 Once these coefficients are known, the inter-species compatibility is obtained by the relation $\chi_{\alpha\beta}(T) = (v_{ref}/k_BT).(\delta_\alpha(T) - \delta_\beta(T))^2$, where the segment reference volume, $\nu_{ref}$, is approximated by $\nu_{ref} \approx \sqrt{\nu_\alpha\nu_\beta}$ and $\delta_\alpha$ are the Hildebrandt solubility parameters. It follows that second-order virial coefficients can be expressed as

$$v_{\alpha\beta}(T) = \left[\chi_{\alpha\beta}(T)\sqrt{\nu_\alpha\nu_\beta} + \frac{v_{\alpha S}(T)\nu_\alpha^2}{2} + \frac{v_{\beta S}(T)\nu_\beta^2}{2}\right](\nu_\alpha\nu_\beta)^{-1} \qquad \text{(A5)}$$

and the remaining mixed third-order virial coefficients, via the mixing rule $w_{\beta\beta\alpha}(T) = [{w_{\beta\beta\beta}}^2(T)w_{\alpha\alpha\alpha}(T)]^{1/3}$.

For the third-order self-interaction virial coefficients, we make use of Eq.(A2) for which we require the species density in the pure phase, $\rho_{0(\alpha)}$, to be equal to the coexistence density $\rho_{coex(\alpha)} = R_{eo}^3 \rho_{0(\alpha)}^{exp}/N$ at which the polymeric liquid coexists with its vapor under the assumption that, due to the very low density of the vapor, the pressure coexistence is approximately null. This leads to the relation $\rho_{coex(\alpha)} \approx -3v_{\alpha\alpha}/4w_{\alpha\alpha\alpha}$. By introducing the dimensionless inverse compressibility $\kappa N = \frac{R_{eo}^3}{\kappa_T \rho_{coex(\alpha)} k_B T} = v_{\alpha\alpha}\rho_{coex(\alpha)} + 2w_{\alpha\alpha\alpha}\rho_{coex(\alpha)}^2$, with $\kappa_T = -(\frac{1}{V})(\partial V/\partial P)_T$, one arrives to the relations

$$v_{\alpha\alpha} = -2\frac{\kappa N+3}{\rho_{coex(\alpha)}} \text{ and } w_{\alpha\alpha\alpha} = 3\frac{\kappa N+2}{\rho_{coex(\alpha)}^2} \quad \text{(A6)}$$

Finally, in order to account for the coarse-graining procedure, the second- and third-order virial coefficients must be readapted such that the molecular volumes of coarse-grained beads are accounted for, i.e. by replacing $\nu_\alpha$ by $\nu_\alpha^{CG}$. For the self-interaction coefficients, one has $v_{\alpha\alpha}^{CG}(T) = -2\left[\chi_{\alpha S}(T) - \frac{1}{2}\right]\nu_S/(\nu_\alpha^{CG})^2$, which will also provide $w_{\alpha\alpha\alpha}^{CG}$(T).

| | Solvent | Chitosan | Chitin | Acetate | Lactate | Surface |
|---|---|---|---|---|---|---|
| $\chi_{\alpha S}$ | **0** | **0.51** | **0.67** | **0.36** | **0.39** | **0.71** |

**Table A2.** Solvent mediated Flory-Huggins parameters used for the study.

## SCMF – Procedure and Technical details

As mentioned in the article, the simulation cell is periodic in the lateral direction, with $L_\parallel = 8R_{eo}$ (i.e. 58nm), and separates two impenetrable walls distant from $L_\perp = 16R_{eo}$ in the perpendicular direction, with a first domain that contains the polymer solution in contact with the bottom substrate, and a second domain of top insulating air that separates the solution from the top wall.

We make use of SCMF simulations to study the properties of the chitosan solution. For this purpose, a collocation grid $\{c\}$ that contains $N_c$ cubing cells of edge $\Delta L$ is used in order to evaluate Eq.(A4) using particle-to-mesh technique [3]. Under such conditions, $\Delta L$ sets the range of non-bonded interactions. It must be smaller than any length scale of physical relevance in order to ensure non-discretization dependent effects. In this study, we take $\Delta L = R_{eo}/\sqrt{N}$.

In the spirit of the formalism developed in [4], we aim to capture the fluctuations of the polymers through the SCMF scheme, which by construction involves independent conformations of polymer chains submitted to fluctuating external background fields

$$\widetilde{\omega}(\mathbf{c}) = \frac{R_{eo}^3}{\Delta \mathrm{L}^3}\frac{\partial(\beta\mathcal{F}_{nb})}{\partial\widetilde{\rho(\mathbf{c})}} \quad \text{(A7)}$$

that mimic the interaction of the polymer with its instantaneous local environment, whereas the fluctuations of ions and dissociation states evolve in the self-consistent field framework. That means they are supposed to instantaneously adopt their mean field values. Between two updates of the fluctuating fields of Eq.(A7), we use Smart-Monte-Carlo moves [5] (SMC) to generate chains conformations from which new densities are recomputed after that each polymer segments had, on average, a possibility to move once. We note that in our formalism, one can completely separate calculation of the electrostatic effects from the Monte-Carlo sampling of the chain conformations. Indeed, the electrostatic effects are accounting for during the sampling because they contribute to the effective potential that acts on the polymer segments and that additionally acts on all sites that can potentially dissociate. The specific dissociation state, however, is never fluctuating but the dissociation degrees of freedom have been integrated out within the mean-field approximation. We perform runs between $10^5$ and $3.10^5$ Monte-Carlo-Steps (MCS) till the equilibrium morphologies are obtained.

Finally, the formalism takes into account a spatially varying dielectric medium because local changes in polymer backbone charges contribute to local variations in the dielectric background. We choose to use a simple volume fraction weighted average constitutive equation for the dielectric medium, that takes the form $\varepsilon(\mathbf{r}) = \varepsilon_0 \sum_{\alpha} \varepsilon_{p(\alpha)} \rho_{\alpha}(\mathbf{r})$ [6].

[1] J. Wang and M. Müller, Microphase Separation of Mixed Polymer Brushes: Dependence of the Morphology on Grafting Density, Composition, Chain-Length Asymmetry, Solvent Quality, and Selectivity, J. Phys. Chem. B **113**, 11384 (2009).

[2] Q. Wang, T. Taniguchi, and G. H. Fredrickson, Self-Consistent Field Theory of Polyelectrolyte Systems, J. Phys. Chem. B **108**, 6733 (2004).

[3] F. A. Detcheverry, H. Kang, K. Ch. Daoulas, M. Müller, P. F. Nealey, and J. J. De Pablo, Monte Carlo Simulations of a Coarse Grain Model for Block Copolymers and Nanocomposites, Macromolecules **41**, 4989 (2008).

[4] F. Léonforte and M. Müller, Functional Poly( *N* -isopropylacrylamide)/Poly(acrylic acid) Mixed Brushes for Controlled Manipulation of Nanoparticles, Macromolecules **49**, 5256 (2016).

[5] P. J. Rossky, J. D. Doll, and H. L. Friedman, Brownian dynamics as smart Monte Carlo simulation, J. Chem. Phys. **69**, 4628 (1978).

[6] U. Welling, M. Müller, H. Shalev, and Y. Tsori, Block Copolymer Ordering in Cylindrical Capacitors, Macromolecules **47**, 1850 (2014).